\documentclass[fleqn,usenatbib]{mnras}

\usepackage{newtxtext,newtxmath}
\usepackage[T1]{fontenc}

\DeclareRobustCommand{\VAN}[3]{#2}
\let\VANthebibliography\thebibliography
\def\thebibliography{\DeclareRobustCommand{\VAN}[3]{##3}\VANthebibliography}

\usepackage{graphicx}	
\usepackage{amsmath}	
\usepackage{orcidlink}

\usepackage{xspace}
\newcommand {\ixpe}{{IXPE}\xspace}

\newcommand {\nustar}{{NuSTAR}\xspace}
\newcommand {\swift}{{Swift/XRT}\xspace} 
\newcommand{\fluxcgs}{erg\,
s$^{-1}$\,cm$^{-2}$}

\title[Hint of a Return? Steady Disk Polarization and a 6–8 keV Rise in 4U 1957+115]{Hint of a Return? Steady Disk Polarization and a 6–8 keV Rise in 4U 1957+115}

\author[Y.-S. Ling and F. Xie]{
Yu-Shan Ling,$^{1}$\orcidlink{0009-0002-4994-2528}
and Fei Xie$^{1}$\thanks{Corresponding author: xief@gxu.edu.cn}\orcidlink{0000-0002-0105-5826}
\\
$^{1}$Guangxi Key Laboratory for Relativistic Astrophysics, School of Physical Science and Technology, Guangxi University
}

\date{Accepted XXX. Received YYY; in original form ZZZ}

\pubyear{\the\year{}}

\begin{document}
\label{firstpage}
\pagerange{\pageref{firstpage}--\pageref{lastpage}}
\maketitle

\begin{abstract}
We present the results of a second X-ray polarimetric observation of 4U~1957+115, a persistent black hole low-mass X-ray binary. \ixpe observed this source in October and November 2025 for a net exposure of ${\sim}$690\,ks, simultaneously with \nustar and \swift. In the 2--8\,keV energy band we measure a polarization degree of $(2.0\pm0.3)$\% at a polarization angle of $(-42\pm5)^{\circ}$, consistent with the values obtained in the previous observation performed in May 2023. The polarization degree stays close to 2\% in the 2--6\,keV energy band and rises to $(8\pm2)$\% in the 6--8\,keV band, where the polarization had not previously been detected. Across the full 2--8\,keV band, the polarization angle shows no significant variations with energy. The broad-band spectrum is dominated by the accretion disk, which accounts for more than 99\% of the 2--8\,keV flux; a relativistic disk model returns a formally high spin but fits significantly worse than a non-relativistic multicolor disk model, so the spin is poorly constrained by the present spectral models. The high-energy rise of polarization degree, although suggestive of returning radiation, currently lacks both a spectral signature and a polarization angle rotation, and longer exposures with coverage beyond the current band will be required to establish it.
\end{abstract}



\section{Introduction}
4U~1957+115 is a low-mass X-ray binary (LMXB), a system in which a compact object accretes matter from a low-mass companion through Roche-lobe overflow and forms an accretion disk. After being cataloged as 3U~1956+11 \citep{Giacconi1974}, it entered the fourth Uhuru catalog as 4U~1957+11 \citep{Forman1978}, and was identified with the optical star V1408~Aql by \citet{Margon1978}. A 9.3\,h modulation of the optical light curve was found by \citet{Thorstensen1987} and is now established as the orbital period \citep{Gomez2015}.

4U~1957+115 has remained in the high/soft, disk-dominated state, with no low/hard transition ever reported \citep{Wijnands2002, Nowak2008, Barillier2023}.
No radio jet has been detected with an upper limit being the most stringent yet obtained for any black hole (BH) in the soft state \citep{Russell2011, Maccarone2020}.
No type I X-ray bursts or pulsations have been reported, which argues against a neutron star as the accreting compact object \citep{Maccarone2020}.
Its optical and X-ray fluxes are correlated over years \citep{Russell2010}, as expected if the optical emission is reprocessed X-radiation from the disk.
4U~1957+115 thus offers a disk-dominated, jet-free laboratory in which the polarimetric signature of the accretion disk can be studied without the contamination of a state transition.

The system parameters, by contrast, remain poorly determined. Gaia EDR3 \citep{Gaia2021} constrains the distance weakly: the probability distribution peaks at 6\,kpc yet keeps 17\% of its weight between 15 and 30\,kpc; combining it with X-ray spectroscopy from other missions yields a mass probability 50\% of which lies below 7.2\,M$_{\odot}$, with 22\% between 2 and 5\,M$_{\odot}$, and places the peak of the joint mass-distance distribution at 4.6\,M$_{\odot}$ and D = 7.8\,kpc \citep{Barillier2023}.
Reported inclinations span from $13^{\circ}$ to $78^{\circ}$: the absence of eclipses and of any orbital modulation at X-ray wavelengths \citep{Wijnands2002} excludes the most edge-on geometries, while the optical light curve has been modeled at both extremes, $\sim 13^{\circ}$ \citep{Gomez2015} and $70^{\circ}$--$75^{\circ}$ \citep{Hakala1999}, and fits to the disk continuum reach $\sim 78^{\circ}$ \citep{Maitra2014}.
The spin is consistently found to be high, but its value tracks the assumed mass and distance: $a \gtrsim 0.9$ for a 3\,M$_{\odot}$ BH at the nearest allowed distance, rising toward unity as mass and distance increase \citep{Nowak2012}, $0.95$ from reflection spectroscopy \citep{Draghis2023}, and $0.85$ for a 4--6\,M$_{\odot}$ BH at 7\,kpc \citep{Sharma2021}.
None of these four parameters is determined independently; each is degenerate with the others.

X-ray polarimetry offers a way out of part of this degeneracy. In the soft state, the radiation emerges from an optically thick, geometrically thin disk after repeated electron scattering and is therefore linearly polarized \citep{Chandrasekhar1960, Sobolev1963}. For a semi-infinite, pure-scattering atmosphere, the polarization degree (PD) increases with inclination, reaching 11.7\% for an edge-on disk, and is independent of photon energy. Two relativistic effects modify this picture: the rapid orbital motion of the disk material and the light bending near the BH reduce the net PD, and a fraction of the photons are bent back onto the disk and re-scattered there as returning radiation, which further depolarizes the flux and rotates its polarization angle \citep[PA;][]{Connors1980, Schnittman2009}. Because the returning radiation fraction grows as the inner disk radius approaches the horizon, these effects are strongest for rapidly spinning black holes, and they imprint an energy dependence: the PD rises with energy while the PA rotates.

4U~1957+115 was observed by the Imaging X-ray Polarimetry Explorer (\ixpe) in May 2023 for an exposure of 571\,ks.
\citet{Marra2024} measured PD = $(1.9\pm0.6)\%$ at PA = $(-41.8\pm7.9)^{\circ}$ in the 2--8\,keV band, with the PD rising from about 1.6\% between 2 and 3\,keV to about 3.1\% between 4.3 and 6.0\,keV, while the PA shows no significant variation with energy.
They interpreted the rise in PD as a signature of returning radiation and argued that, if the albedo of the disk is large enough, the 90$^\circ$ rotation of the PA that returning radiation produces is displaced below 2\,keV, leaving the PA approximately constant within the \ixpe band. Under this interpretation, spins below 0.96 and inclinations below $50^\circ$ are disfavored.
\citet{Kushwaha2023} obtained a consistent PD of $(1.95\pm0.37)\%$ at PA of $(-42.8\pm5.4)^{\circ}$ and likewise found the PD to increase with energy, but found instead a declining trend of the PA with energy from about $-30^{\circ}$ to $-50^{\circ}$ across the band, which they interpreted as the switching of the PA produced by returning radiation in a highly inclined, rapidly spinning system.

\citet{Marra2024} reported in the 6--8\,keV energy band no significant polarization for 2023 data, with measured value falling below the 99\% minimum detectable polarization (MDP$_{99}$). We therefore analyzed a second \ixpe observation of 4U~1957+115, performed in October and November 2025, which accumulated a net exposure of 692\,ks over the three detector units. The observation was coordinated with the Nuclear Spectroscopic Telescope Array \citep[\nustar;][]{Harrison2013} and the X-Ray Telescope on board the Neil Gehrels Swift Observatory \citep[\swift;][]{Burrows2005}, so that the broad-band continuum, and hence the spectral state, is constrained at the epoch at which the polarization is measured; we also re-analyzed the 2023 pointing with an identical reduction, binning, and fitting procedure so that the two epochs are compared on the same footing. Section~\ref{sec:obs} describes the observations and the data reduction, Section~\ref{sec:res} presents the polarimetric and spectral results, Section~\ref{sec:dis} discusses their implications, and Section~\ref{sec:con} summarizes our conclusions.

\section{Observations and data reduction}\label{sec:obs}

The present work is based on a coordinated multi-mission data set of 4U~1957+115 in October and November 2025, built around an X-ray polarimetric pointing with \ixpe and complemented by hard-band coverage from \nustar and soft-band snapshots from \swift. In addition, we also used the \ixpe observations in May 2023 to perform a polarization comparison.
A list of the observations used in our work is given in Table~\ref{tab:Obs_dataset}.

\ixpe \citep{Weisskopf2022,Soffitta2021} was pointed at 4U~1957+115 on 21 October and 21 November 2025 (ObsID 04251199), accumulating a net exposure of $\sim$692\,ks summed over its three detector units (DUs). Level 2 event files were retrieved from the \texttt{HEASARC} archive and passed through the background rejection prescription of \citet{DiMarco2023} and \citet{DiMarco26_guide}.
A single circular aperture of radius $80^{\prime\prime}$, centered on the source position, was adopted for all three DUs; the background was sampled from a co-centered annulus spanning $150^{\prime\prime}$--$240^{\prime\prime}$. The aperture and annulus were defined using SAOImage DS9 \citep{Joye2003}, v7.5.

Model-independent estimates of the normalized Stokes parameters $Q/I$ and $U/I$, with the PD and PA, were obtained with the \texttt{PCUBE} algorithm of the \texttt{ixpeobssim} package \cite[version 33.2.1]{Baldini2022} run in its unweighted configuration with the response matrix of 20250701, v013. 
For spectro-polarimetric fitting, we adopt the weighted analysis method \citep{DiMarco22_weights} and the weighted-generated Stokes $I$, $Q$, and $U$ spectra with the \texttt{PHA1}, \texttt{PHA1Q}, and \texttt{PHA1U} algorithms in the same package.
The $I$ spectra were binned to at least 30 counts per channel, whereas the $Q$ and $U$ spectra were rebinned to a constant width of 200 eV.
Using \texttt{XSPEC} \citep[version 12.15.1]{Arnaud1996} and the \texttt{wilm} abundance \citep{Wilms2000}, all \ixpe data were analyzed over the 2--8\,keV energy band.

\nustar \citep{Harrison2013} observed 4U~1957+115 twice, ObsIDs 91102338001 and 91102338002; however, the exposure time of the first observation was only 0.3\,ks, so we only used the second observation, which had an exposure of 21\,ks.
For each module, source counts were collected from a circular region of radius $90^{\prime\prime}$ centered on the cataloged position, while the background was estimated from a region of the same radius located away from the source on the same detector.
The \nustar spectra were restricted to 3--25\,keV to suppress the contribution of the background, which becomes dominant only above 25\,keV, and binned following the optimal-binning prescription of \citealt{Kaastra2016}, with a minimum of 30 counts per bin.

\swift \citep{Burrows2005} monitored 4U~1957+115 in four observations simultaneous with \ixpe (ObsIDs: 03400199001, 00088975006, 00088975007 and 00088975008) with a cumulative exposure of $\sim$10\,ks. All of these observations were carried out in the Windowed Timing mode. We generated the 0.3--10\,keV X-ray spectrum and light curve for each snapshot using the online data-products generator provided by the UK Swift Science Data Centre\footnote{\url{https://www.swift.ac.uk/user_objects/}} \citep{Evans2007,Evans2009}. The spectra were binned until a minimum of 30 counts per channel was reached.

\begin{table}
	\centering
	\scriptsize
	\caption{\ixpe, \nustar, and \swift observations of 4U~1957+115.}
	\label{tab:Obs_dataset}
	\begin{tabular}{lccccc}
		\hline
		Instrument & ObsID & Epoch & Segments & Date & Exposure\,ks\\
		\hline
		\ixpe & 04251199a & \#1 & A & 2025-10-21 & 147\\
		& 04251199b & \#2 & B & 2025-11-21 & 547\\
		\nustar & 91102338002 & \#3 & A & 2025-10-25 & 21\\
		\swift & 03400199001 & \#4 & A & 2025-10-23 & 2\\
		& 00088975006 & \#5 & B & 2025-11-20 & 3\\
		& 00088975007 & \#6 & B & 2025-11-24 & 3\\
		& 00088975008 & \#7 & B & 2025-11-28 & 3\\
		\hline
		\ixpe & 02006601 &&& 2023-05-12 & 571\\
		\hline
	\end{tabular}
\end{table}

\begin{figure}
	\includegraphics[width=\columnwidth]{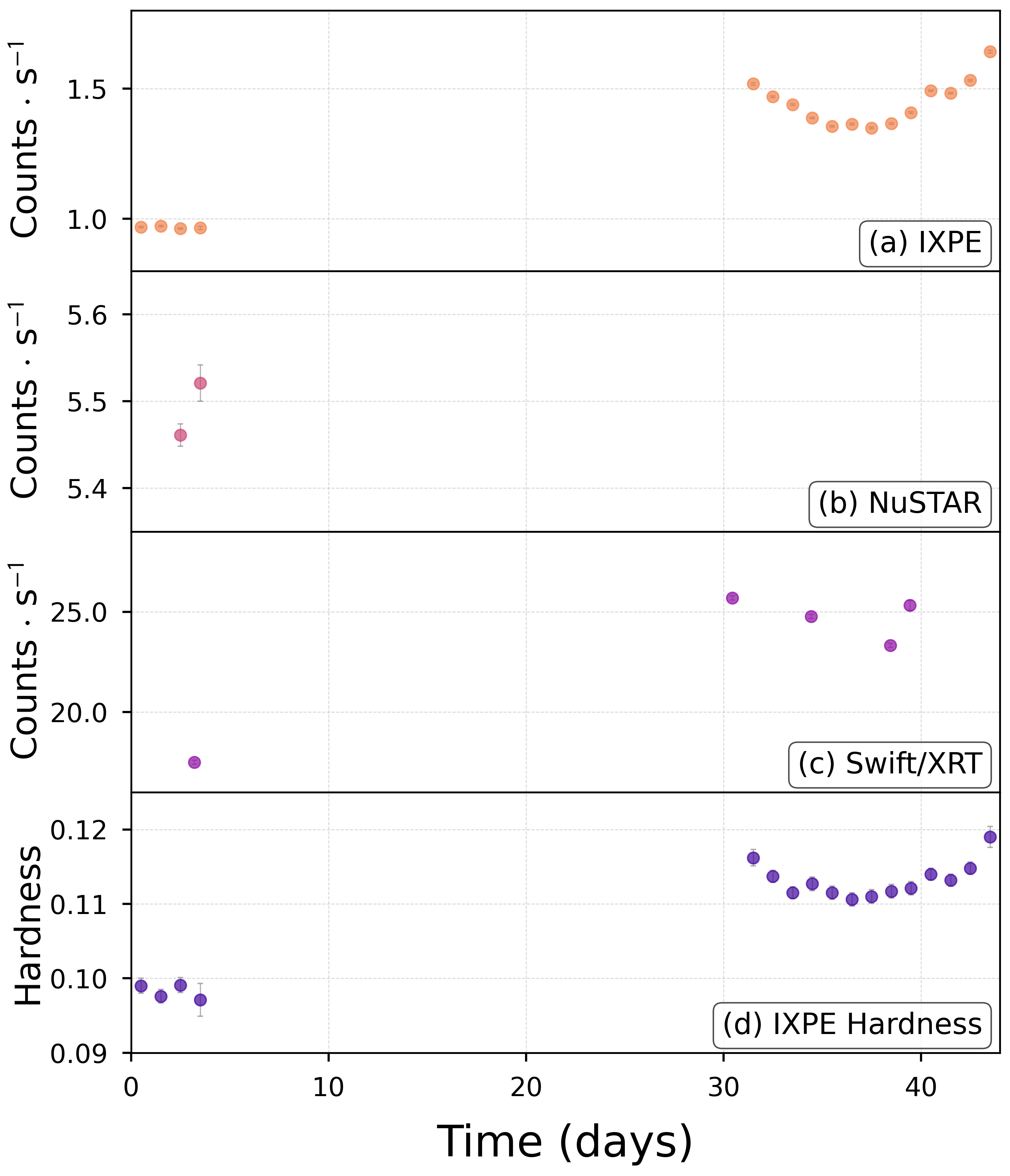}
    \caption{The first three subplots show the light curves of \ixpe, \nustar, and \swift, while the fourth subplot shows the hardness ratio (4--8\,keV / 2--4\,keV) of \ixpe, with a bin size of 1\,day.}
    \label{fig:Light_Curves}
\end{figure}

\section{Results}\label{sec:res}
As shown in Figure~\ref{fig:Light_Curves}, considering the variation in count rate and hardness, both the 2025 \ixpe data and all other observations can be naturally divided into two segments, and the classification results are listed in Table~\ref{tab:Obs_dataset}.
Since the two segments present different flux and hardness, we conducted independent polarization and energy spectrum analyses for segments~A and B.

\subsection{Polarimetric results}

We first obtained model-independent measurements of the X-ray polarization using the \texttt{PCUBE} algorithm. The results are reported in Table~\ref{tab:2025_Pcube_results}.
In the 2--8\,keV band, the PD measured for segment~A lies below MDP$_{99}$. For segment~B, the polarization is consistent with that obtained over the full, time-averaged dataset. The latter corresponds to a PD of $\sim$2\%, together with a PA of $\sim$-42$^{\circ}$.
Within the uncertainties, both the PD and the PA agree with those measured from the May 2023 observation of 4U~1957+115 \citep{Marra2024}.

\begin{figure*}
    \centering
    \caption{PD and PA of 4U~1957+115 in different energy bands based on 2025 observation (left). Comparison of PD and PA of 4U~1957+115 in different energy bands based on observations from 2023 and 2025 (right). Errors are reported at 68\% CL.}
    \includegraphics[width=0.48\textwidth]{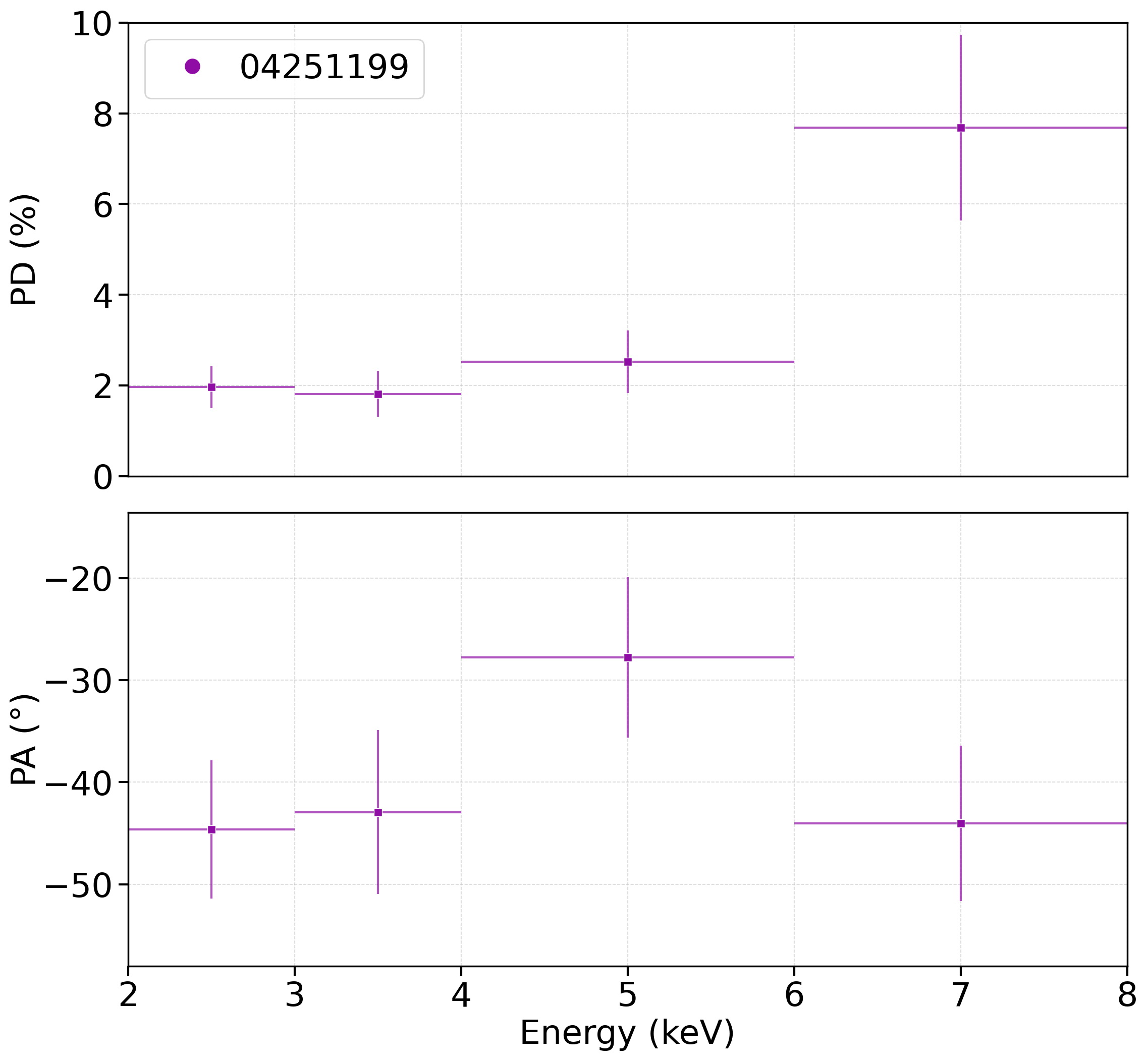}
    \includegraphics[width=0.48\textwidth]{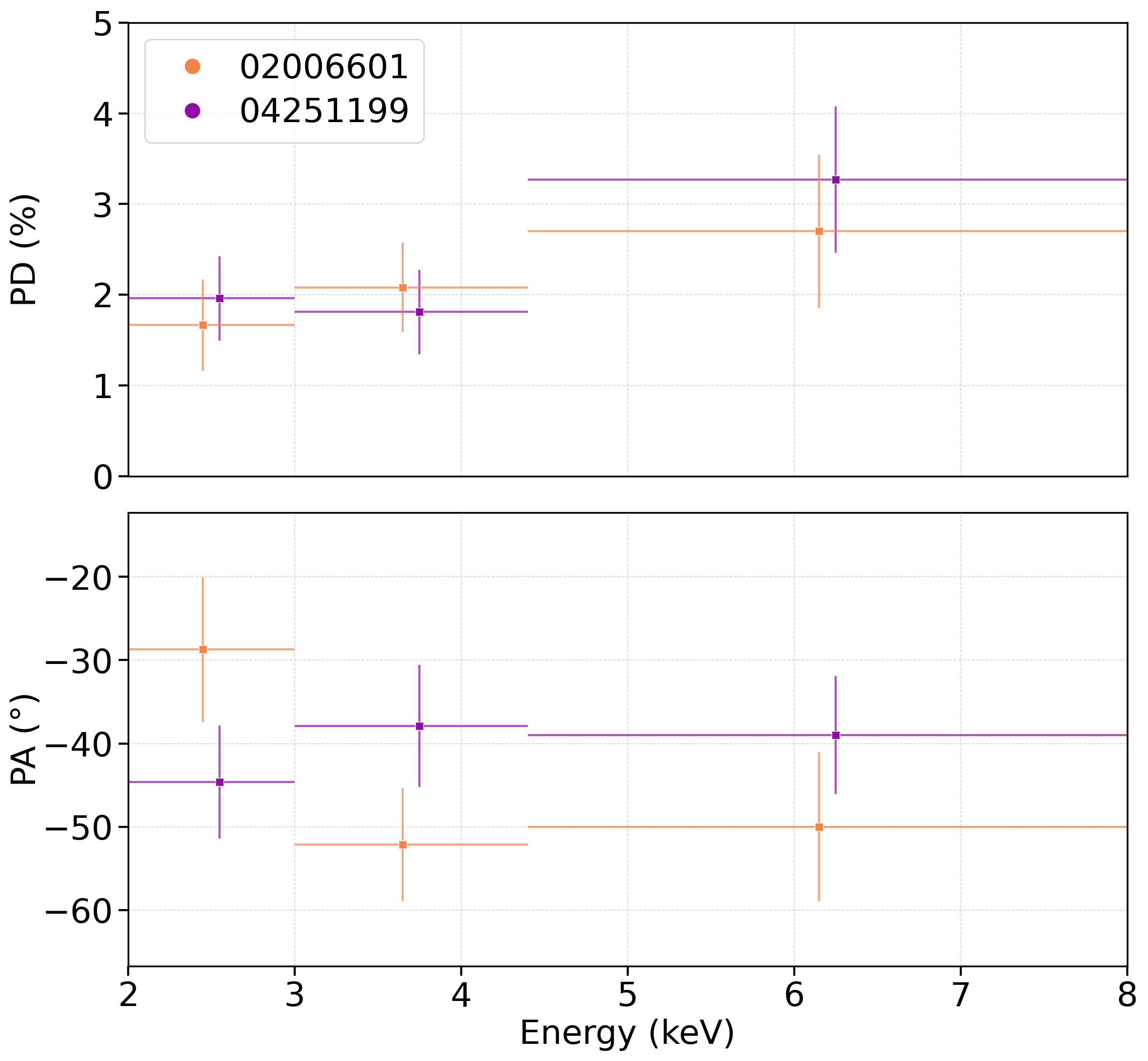}
    \label{fig:PD_PA_energy}
\end{figure*}

Table~\ref{tab:2025_Pcube_energy_results} and Figure~\ref{fig:PD_PA_energy} (left) show the polarization in different energy bands.
In the low-energy bands, the PD remains stable at $\sim$2\%, while it approaches $\sim$8\% in the 6--8\,keV band. This observation obtains the high PD of 4U~1957+115 in the high-energy band for the first time.
Although the PA in the 4--6\,keV band differs from the other energy bins, this difference is only $\sim$1.8$\sigma$ and not significant at a level that would allow us to claim a real PA change, so we attribute it to a statistical fluctuation.

Adopting a revised energy binning (2--3, 3--4.4, and 4.4--8\,keV), the PD in every bin lies above the MDP$_{99}$ for both the 2023 and 2025 observations; the polarization properties of the two observations are compared in the right panel of Figure~\ref{fig:PD_PA_energy}. The PDs of the two observations are consistent within the uncertainties, which is consistent with the source remaining in a stable spectral state. By contrast, the energy dependence of the PA differs between the two observations. \citet{Kushwaha2023} proposed that the PA of the 2023 observation decreases with energy as a power law, whereas \citet{Marra2024} found it to be constant. The 2025 observation shows no evidence of such a trend and instead remains constant with energy.
The detailed measurements are listed in Table~\ref{tab:2023_2025_Pcube_results}.

\begin{table}
	\centering
	\caption{Polarization properties of segment A, segment B, and the full observation in 2--8\,keV based on the 2025 observation. Errors are reported at 68\% CL.}
	\label{tab:2025_Pcube_results}
	\begin{tabular}{lccc}
		\hline
		& 04251199a & 04251199b & 04251199\\
		\hline
		$Q/I$ & $0.3\pm0.8$ & $0.1\pm0.3$ & $0.2\pm0.3$\\
		$U/I$ & $-2.2\pm0.8$ & $-1.9\pm0.3$ & $-2.0\pm0.3$\\
		PA & $-41\pm10$ & $-43\pm5$ & $-42\pm5$\\
		PD & $2.3\pm0.8$ & $2.0\pm0.3$ & $2.0\pm0.3$\\
		MDP$_{99}$ & 2.5 & 1.0 & 1.0\\
		\hline
	\end{tabular}
\end{table}

\begin{table}
	\centering
	\caption{Polarization properties of 4U~1957+115 in different energy bands based on full 2025 observation. Errors are reported at 68\% CL.}
	\label{tab:2025_Pcube_energy_results}
	\begin{tabular}{lcccc}
		\hline
		& 2--3\,keV & 3--4\,keV & 4--6\,keV & 6--8\,keV\\
		\hline
		$Q/I$ & $0.0\pm0.5$ & $0.1\pm0.5$ & $1.4\pm0.7$ & $0.3\pm2.0$\\
		$U/I$ & $-2.0\pm0.5$ & $-1.8\pm0.5$ & $-2.1\pm0.7$ & $-7.7\pm2.0$\\
		PA & $-45\pm7$ & $-43\pm8$ & $-28\pm8$ & $-44\pm8$\\
		PD & $2.0\pm0.5$ & $1.8\pm0.5$ & $2.5\pm0.7$ & $7.7\pm2.0$\\
		MDP$_{99}$ & 1.4 & 1.5 & 2.1 & 6.2\\
		\hline
	\end{tabular}
\end{table}

\begin{table*}
	\centering
	\caption{Comparison of polarization properties of 4U~1957+115 in different energy bands based on observations from 2023 and 2025. Errors are reported at 68\% CL.}
	\label{tab:2023_2025_Pcube_results}
	\begin{tabular}{lccc@{\hskip 18pt}ccc}
		\hline
		& \multicolumn{3}{c}{02006601} & \multicolumn{3}{c}{04251199}\\
		\hline
		& 2--3\,keV & 3--4.4\,keV & 4.4--8\,keV
		& 2--3\,keV & 3--4.4\,keV & 4.4--8\,keV\\
		\hline
		$Q/I$     & $0.9\pm0.5$ & $-0.5\pm0.5$ & $-0.5\pm0.8$
		          & $0.0\pm0.5$ & $0.4\pm0.5$ & $0.7\pm0.8$\\
		$U/I$     & $-1.4\pm0.5$ & $-2.0\pm0.5$ & $-2.7\pm0.8$
		          & $-2.0\pm0.5$ & $-1.8\pm0.5$ & $-3.2\pm0.8$\\
		PA        & $-29\pm9$ & $-52\pm7$ & $-50\pm9$
		          & $-45\pm7$ & $-38\pm7$ & $-39\pm7$\\
		PD        & $1.7\pm0.5$ & $2.1\pm0.5$ & $2.7\pm0.8$
		          & $2.0\pm0.5$ & $1.8\pm0.5$ & $3.3\pm0.8$\\
		MDP$_{99}$& 1.5 & 1.5 & 2.6
		          & 1.4 & 1.4 & 2.4\\
		\hline
	\end{tabular}
\end{table*}

\subsection{Spectral analysis}

\begin{figure*}
  \centering
  \caption{Spectra of model~1 (left) and model~2 (right) for segment~A.}
  \includegraphics[width=0.45\textwidth]{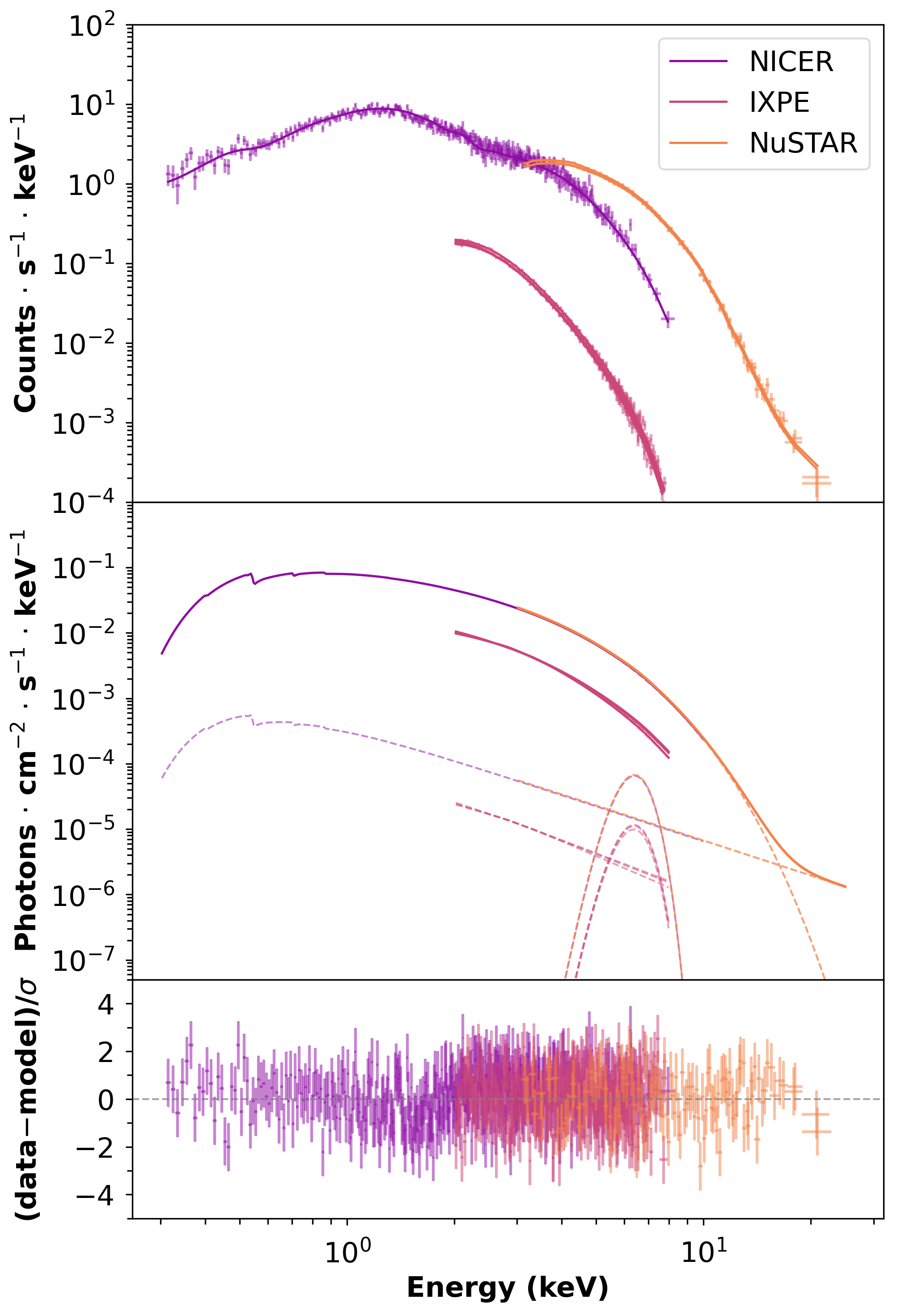}
  \includegraphics[width=0.45\textwidth]{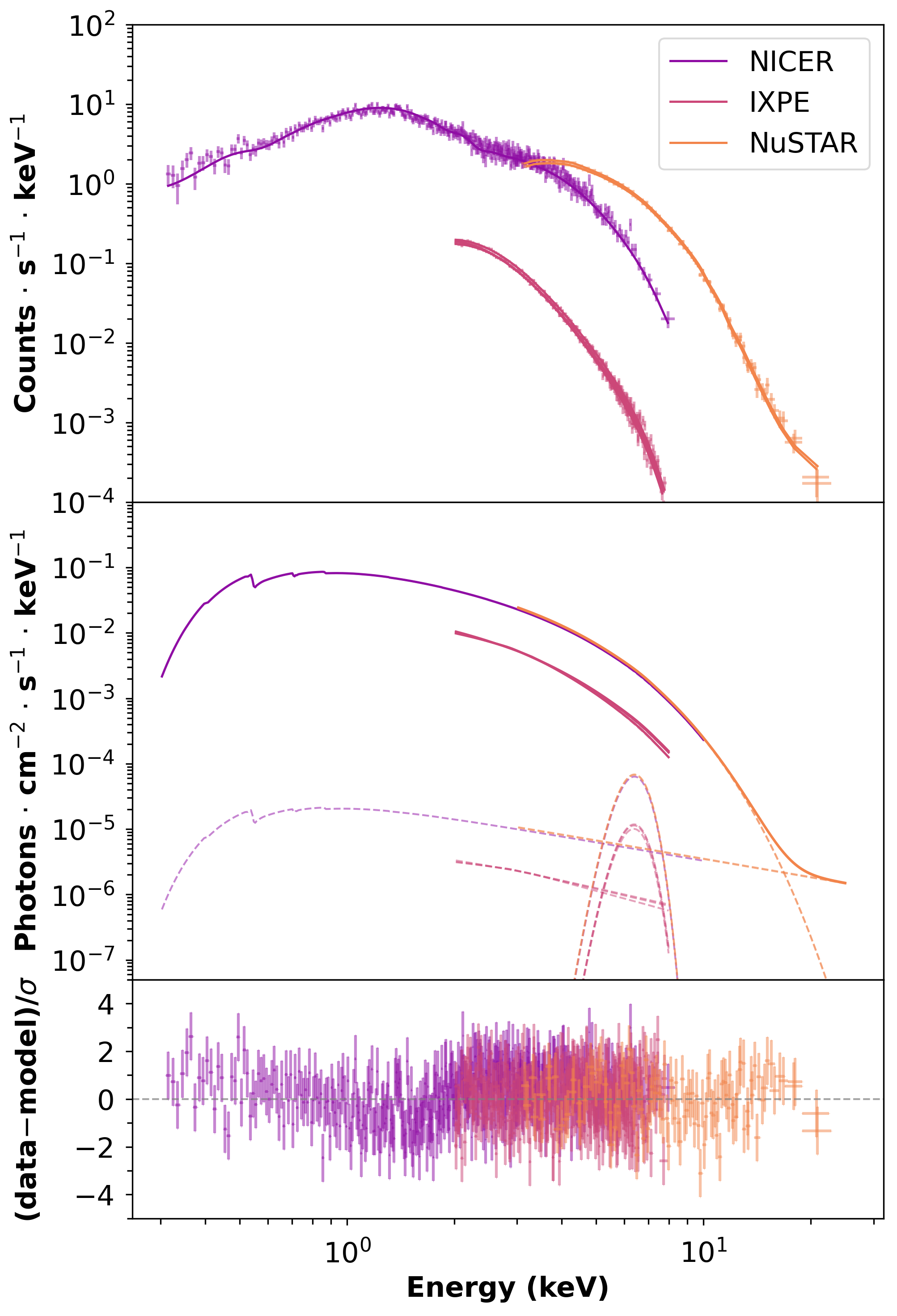}

  \label{fig:spectral_segmentA}
\end{figure*}

As the two 2025 observations of 4U~1957+115 were separated by nearly one month, we treated them with different spectral-fitting strategies.
For the segment~A, the high-energy \nustar data allow a broad-band spectral analysis over a wider energy range; for the segment~B, only the hydrogen absorption and the thermal component can be constrained.
We first tried a simple phenomenological model, model~1: \texttt{MBPO*TBABS*(DISKBB+POWERLAW+GAUSS)}, for segment~A. The \texttt{MBPO} is a multiplicative cross-calibration model used to reconcile discrepancies among the different instruments (For details, see \citet{Krawczynski2022} and \citet{Ling2026}).
The model provides a satisfactory fit ($\chi^2/\rm{d.o.f.}=889/860$) and the continuum is clearly disk-dominated (see Table~\ref{tab:epoch1_model1_model2_xspec_results} and Figure~\ref{fig:spectral_segmentA}), with a weak Comptonized component ($\leq1\%$).
A broad Gaussian line at 6.4\,keV ($\sigma=0.6\pm0.3$\,keV) is also detected, consistent with the fluorescence iron K$_{\alpha}$ line.
These results confirm that the X-ray emission of 4U~1957+115 is dominated by the accretion disk.

We then replaced the \texttt{diskbb} model with the relativistic Kerr-disk model, as model~2: \texttt{MBPO*TBABS*(KERRBB+POWERLAW+GAUSS)}.
Following \citealt{Marra2024}, we fixed the BH mass, distance, and inclination, leaving the spin $a$ and the accretion rate free to vary.
As shown in Table~\ref{tab:epoch1_model1_model2_xspec_results}, although model~2 yields a formally high spin, $a=0.9956^{+0.0003}_{-0.0005}$, it fits the data significantly worse than model~1 ($\chi^2/\rm{d.o.f.}=958/860$) despite the same number of degrees of freedom. The spin is strongly degenerate with other \texttt{KERRBB} parameters, and the non-relativistic \texttt{DISKBB} model in fact provides a better fit, showing that the X-ray continuum alone does not allow a reliable estimate of the BH spin in 4U~1957+115.

For the segment~B, no hard X-ray data are available, so the Comptonization tail and the width of the iron line cannot be constrained.
We therefore froze the parameters of this two components expect for normalization.
The \swift observations of this epoch include several snapshots: two for each of ObsIDs 00088975006 and 00088975007, and three for 00088975008.
As the source varies slightly, an independent Norm of \texttt{MBPO} model was allowed for each of them.

The absorption and disk parameters were left free and the first is consistent with the segment~A value ($N_{\rm{H}}=(1.48\pm0.03)\times10^{21}\,\rm{cm}^{-2}$, while the disk temperature is slightly higher $kT_{\rm{in}}=1.55\pm0.01\,\rm{keV}$) consistent with a $\sim$1.4 times flux increase (see Table~\ref{tab:epoch2_model1_xspec_results}).
The source thus remained in the high/soft state throughout the 2025 observations (see Fig.~\ref{fig:Light_Curves}), and the same continuum is used as the baseline for the spectro-polarimetric analysis of this segment.

\begin{table}
	\centering
	\caption{XSPEC fitting results of model~1 and model~2 for segment~A. For unlisted \texttt{MBPO} parameters, d$\Gamma_1$ and d$\Gamma_2$ are fixed at 0, while E$_{\rm br}$ and NORM are fixed at 1. The fluxes are calculated in the 2--8\,keV range. Errors are reported at 68\% CL. Upper limits are reported at 90\% CL.}
	\label{tab:epoch1_model1_model2_xspec_results}
	\small
	\setlength{\tabcolsep}{4pt}
	\renewcommand{\arraystretch}{1.08}
	\begin{tabular}{llcc}
		\hline
		& & \multicolumn{2}{c}{Best-fit values}\\
		Component & Parameter (unit) & Model~1 & Model~2\\
		\hline
		TBABS & $N_{\rm H}$ (10$^{21}$ cm$^{-2}$) & $1.50^{+0.07}_{-0.06}$ & $1.87^{+0.07}_{-0.04}$\\[3pt]
		DISKBB & $T_{\rm in}$ (keV) & $1.303\pm0.004$ & -\\
		& norm & $11.2\pm0.1$ & -\\[3pt]
		KERRBB & $\eta$ & - & $[0]$\\
		& $a$ & - & $0.9956^{+0.0003}_{-0.0005}$\\
		& $i$ (deg) & - & $[75]$\\
		& Mbh ($M_\odot$) & - & $[4.6]$\\
		& Mdd (Mdd$_{0}$, 10$^{-2}$) & - & $2.03^{+0.04}_{-0.03}$\\
		& Dbh (kpc) & - & $[7.8]$\\
		& hd & - & $[1.7]$\\
		& rflag & - & $[1]$\\
		& lflag & - & $[0]$\\
		& norm & - & $[1]$\\[3pt]
		POWERLAW & PhoIndex & $1.8^{+0.5}_{-0.6}$ & $0.9\pm0.6$\\
		& norm & $<4.5\times10^{-3}$ & $<5.6\times10^{-4}$\\[3pt]
		GAUSS & Line (keV) & $[6.4]$ & $[6.4]$\\
		& Sigma (keV) & $0.61\pm0.26$ & $0.54^{+0.24}_{-0.21}$\\
		& norm (10$^{-4}$) & $1.00^{+0.48}_{-0.40}$ & $0.86^{+0.44}_{-0.27}$\\
		& equivalent width (keV) & $0.038^{+0.019}_{-0.017}$ & $0.034^{+0.014}_{-0.015}$\\[3pt]
		\hline
		\#1~DU1 & d$\Gamma_1$ & $0.03^{+0.07}_{-0.05}$ & $0.09\pm0.04$\\
		& d$\Gamma_2$ & $-0.31^{+0.03}_{-0.04}$ & $-0.30^{+0.03}_{-0.04}$\\
		& E$_{\rm br}$ (keV) & $2.9\pm0.2$ & $2.9\pm0.1$\\
		& norm & $0.228\pm0.003$ & $0.235\pm0.002$\\[3pt]
		\#1~DU2 & d$\Gamma_1$ & $-0.15\pm0.05$ & $-0.09\pm0.03$\\
		& d$\Gamma_2$ & $-0.57^{+0.07}_{-0.15}$ & $-0.55^{+0.06}_{-0.07}$\\
		& E$_{\rm br}$ (keV) & $3.4^{+0.5}_{-0.3}$ & $3.3^{+0.2}_{-0.1}$\\
		& norm & $0.218^{+0.006}_{-0.009}$ & $0.228^{+0.003}_{-0.005}$\\[3pt]
		\#1~DU3 & d$\Gamma_1$ & $0.10^{+0.08}_{-0.06}$ & $0.16^{+0.05}_{-0.04}$\\
		& d$\Gamma_2$ & $-0.35\pm0.03$ & $-0.34\pm0.03$\\
		& E$_{\rm br}$ (keV) & $2.8\pm0.1$ & $2.8\pm0.1$\\
		& norm & $0.228\pm0.003$ & $0.236\pm0.002$\\[3pt]
		\#3~FPMA & norm & $1.04\pm0.01$ & $1.08\pm0.01$\\
		\#3~FPMB & norm & $1.02\pm0.01$ & $1.06\pm0.01$\\
		\hline
		& $\chi^2/{\rm d.o.f.}$ & $889/860$ & $958/860$\\
		\hline
		Total & flux (10$^{-10}$ \fluxcgs) & 3.84 & 3.74\\
		DISKBB & flux (10$^{-10}$ \fluxcgs) & 3.81 & -\\
		KERRBB & flux (10$^{-10}$ \fluxcgs) & - & 3.73\\
		POWERLAW & flux (10$^{-12}$ \fluxcgs) & 1.25 & 0.89\\
		GAUSS & flux (10$^{-12}$ \fluxcgs) & 1.03 & 0.29\\
		\hline
	\end{tabular}
\end{table}

\begin{table}
	\centering
	\caption{\texttt{XSPEC} fitting results of model~1 for segment~B. For unlisted \texttt{MBPO} parameters, d$\Gamma_1$ and d$\Gamma_2$ are fixed at 0, while E$_{\rm br}$ and NORM are fixed at 1. The fluxes are calculated in the 2--8\,keV range. Errors are reported at 68\% CL. Upper limits are reported at 90\% CL.}
	\label{tab:epoch2_model1_xspec_results}
	\begin{tabular}{lcc}
		\hline
		\multicolumn{3}{c}{MBPO*TBABS*(DISKBB+POWERLAW+GAUSS)}\\
		\hline
		Component & Parameter (unit) & Values\\
		\hline
		TBABS & $N_{H}$ (10$^{21}$ cm$^{-2}$) & $1.48\pm0.03$\\
		DISKBB & $T_{\rm in}$ (keV) & $1.55\pm0.01$\\
		& norm & $7.3\pm0.1$\\
		POWERLAW & PhoIndex & $[1.8]$\\
		& norm (10$^{-4}$) & $<5.7$\\
		GAUSS & Line (keV) & $[6.4]$\\
		& Sigma (keV) & $[0.61]$\\
		& norm (10$^{-5}$) & $<2.6$\\
		& equivalent width (keV) & $<0.052$\\
		\hline
		\#5 Snapshot1 & Norm & $[1]$\\
		\#5 Snapshot2 & Norm & $1.05\pm0.01$\\
		\#6 Snapshot1 & Norm & $1.08\pm0.01$\\
		\#6 Snapshot2 & Norm & $1.07\pm0.01$\\
		\#7 Snapshot1 & Norm & $1.02\pm0.01$\\
		\#7 Snapshot2 & Norm & $1.04\pm0.01$\\
		\#7 Snapshot3 & Norm & $1.44\pm0.01$\\
		\#2 DU1 & d$\Gamma_1$ & $-0.06_{-0.02}^{+0.03}$\\
		& d$\Gamma_2$ & $-0.41\pm0.02$\\
		& E$_{\rm br}$ (keV) & $2.9\pm0.1$\\
		& Norm & $1.00\pm0.01$\\
		\#2 DU2 & d$\Gamma_1$ & $-0.09\pm0.02$\\
		& d$\Gamma_2$ & $-0.62\pm0.02$\\
		& E$_{\rm br}$ (keV) & $3.0\pm0.1$\\
		& Norm & $1.01\pm0.01$\\
		\#2 DU3 & d$\Gamma_1$ & $-0.05\pm0.02$\\
		& d$\Gamma_2$ & $-0.49\pm0.02$\\
		& E$_{\rm br}$ (keV) & $3.1\pm0.1$\\
		& Norm & $0.99\pm0.01$\\
		\hline
		$\chi^2/\rm{d.o.f.}$ && 3286/3140\\
		\hline
		Total & flux (10$^{-10}$ \fluxcgs) & 5.30 \\
		DISKBB & flux (10$^{-10}$ \fluxcgs) & 5.30 \\
		POWERLAW & flux (10$^{-12}$ \fluxcgs) & <1.74 \\
		GAUSS & flux (10$^{-12}$ \fluxcgs) & <0.28 \\
		\hline
	\end{tabular}
\end{table}

\subsection{Spectro-polarimetric results}

Because the PD during segment~A was below MDP$_{99}$, the spectro-polarimetric analysis presented here is restricted to segment~B.
The Stokes $I$, $Q$, and $U$ spectra from the 3 DUs were fitted simultaneously in the 2–8 keV band with the model \texttt{MBPO*TBABS*(DISKBB+POWERLAW+GAUSS)}, in which the spectral parameters were fixed to the values obtained from the Stokes $I$ fit, leaving only the polarimetric parameters free.
For the broad-band polarization we first adopted a constant-polarization description, \texttt{MBPO*TBABS*POLCONST*(DISKBB+POWERLAW+GAUSS)}, which yielded PD = $(1.8\pm0.3)$\% and PA = $(-43\pm4)^{\circ}$ at 68\% confidence level (CL), with $\chi^2/{\rm d.o.f.}$ = 692/609. 
Then we replaced the \texttt{POLCONST} with \texttt{POLLIN}, giving PD$_{1\,\rm keV}$ $\le$ 0.9\% at 90\% CL, PD$_{\rm slope}$ = $(0.7^{+0.2}_{-0.1})$\%\,keV$^{-1}$, PA$_{1\,\rm keV}$ = $(-42^{+10}_{-12})^{\circ}$, with $\chi^2/{\rm d.o.f.}$ = 688/607.
The reduction in $\chi^2$ is not significant ($\Delta$AIC = AIC$_{\rm POLLIN}$ - AIC$_{\rm POLCONST}$ = 0, $\Delta$BIC = +8.9) for the additional degrees of freedom, indicating that no clear energy dependence of the polarization is resolved in the segment~B data. Table~\ref{tab:pol} shows the polarization fitting results of the components. Because the flux of \texttt{POWERLAW} and \texttt{GAUSS} components of segment~B is too low, it is difficult to constrain their polarization independently.

\begin{table}
	\centering
	\caption{Spectro-polarimetric results using the spectral model in Table~\ref{tab:epoch2_model1_xspec_results}, applied as MBPO*TBABS*(POL*DISKBB + POL*POWERLAW + POLCONST*GAUSS), the PD and PA of \texttt{GAUSS} are fixed at 0. Errors are at 68\% CL.}
	\label{tab:pol}
	\begin{tabular}{lllcc}
		\hline
		POL model & Component & Parameter (unit) & Value \\
		\hline
		\texttt{POLCONST} & DISKBB & PD (\%) & $1.8\pm0.3$ \\
		&& PA ($^{\circ}$) & $-42\pm4$ \\
        & POWERLAW & PD (\%) & undetermined \\
        && PA ($^{\circ}$) & - \\
		&\multicolumn{2}{l}{$\chi^2/{\rm d.o.f.}$} & $692/607$ \\
		\hline
		\texttt{POLLIN} & DISKBB & PD$_{1\,\rm keV}$ (\%) & $<1.6$ \\
		&& PD$_{\rm slope}$ (\%\,keV$^{-1}$) & $0.6^{+0.3}_{-0.2}$ \\
		&& PA$_{1\,\rm keV}$ ($^{\circ}$) & $-40^{+4}_{-8}$ \\
    	&& PA$_{\rm slope}$ ($^{\circ}$\,keV$^{-1}$) & $[0]$ \\
    	& POWERLAW & PD$_{1\,\rm keV}$ (\%) & undetermined \\
		&& PD$_{\rm slope}$ (\%\,keV$^{-1}$) & - \\
		&& PA$_{1\,\rm keV}$ ($^{\circ}$) & - \\
    	&& PA$_{\rm slope}$ ($^{\circ}$\,keV$^{-1}$) & - \\
		&\multicolumn{2}{l}{$\chi^2/{\rm d.o.f.}$} & $688/605$ \\
		\hline
	\end{tabular}
\end{table}

\section{Discussion}\label{sec:dis}

The 2--8\,keV polarization measured in the 2025 campaign, PD = $(2.0\pm0.3)\%$ at PA = $(-42\pm5)^{\circ}$, agrees within the uncertainties with the values reported from the 2023 \ixpe pointing, PD = $(1.9\pm0.6)\%$ at PA = $(-41.8\pm7.9)^{\circ}$ \citep{Marra2024}.
The spectral parameters of the two observations are also consistent: the inferred column density is unchanged, and the source remained in the high/soft state, with the disk contributing more than 97\% of the 2--8\,keV flux in both observations. The spectral state is essentially unchanged between the two observations, so the two polarimetric measurements can be compared directly.

The PA measured in 2025 shows no systematic change across the energy bands. The largest excursion, $(-28\pm8)^{\circ}$ in the 4--6\,keV bin, deviates by only $\sim$1.8$\sigma$ from the value obtained by combining the remaining energy bins, and is attributed to a statistical fluctuation.
\citet{Kushwaha2023} noted that the PA may decrease across the \ixpe band, and suggested that this could reflect a switch of the PA produced by returning radiation in a highly inclined system harboring a rapidly spinning black hole. 
We therefore repeated the energy-resolved analysis using their choice of energy intervals, with the bin boundaries adjusted slightly so that the PD in every bin lies above MDP$_{99}$.
We find no such trend in 2025 data: the PA remains consistent with a constant value across all three intervals, and our measurement instead supports the energy-independent PA reported for this source by \citet{Marra2024}.

The constancy of the PA does not, however, exclude a contribution from returning radiation. As the spin decreases the ISCO moves outwards and the fraction of photons returning to the disk surface diminishes, so that for a slowly rotating black hole the PA is naturally expected to remain approximately constant; for a rapidly rotating black hole, the rotation of the polarization plane produced by self-irradiation occurs at an energy that decreases with increasing albedo, and for a sufficiently large albedo it is displaced below 2\,keV, again leaving the PA approximately constant across the \ixpe band \citep{Marra2024}. A constant PA is therefore compatible with both cases, and the two are instead separated by the energy dependence of the PD: returning radiation is insufficient to produce a rise of the PD with energy at low spin, whereas at high spin with a large albedo the PD increases with energy \citep{Marra2024}.

The PD rises from $\sim$2\% below 6\,keV to $(7.7\pm2.0)\%$ in 6--8\,keV. No comparable measurement existed before, since in the 2023 observation the PD in this band fell below MDP$_{99}$ \citep{Marra2024}. This rise is detected at $3.8\sigma$ in the 2025 data, so it is suggestive rather than conclusive. Further observations are needed to confirm it.

The spectral data provide no independent support for a change of the emission mechanism at 6--8\,keV, and the reflection contribution ($<3\%$ compared to the total flux) in the \ixpe band is rather weak to influence the fitting results.
The broad-band fit to segment~A shows that the 2--8\,keV continuum is dominated by the accretion disk, which accounts for 99\% of the flux in this band. In segment~B, from which the polarization is measured, the lack of hard X-ray coverage means that neither the \texttt{POWERLAW} nor the \texttt{GAUSS} can be constrained, with these two components retained at their segment~A values; the flux is $\approx$1.4 times higher than in segment~A while the temperature and column density remain unchanged within 68\% CL, so there is no significant change in the spectral state between the two segments.
The spin of the black hole cannot be constrained by these data either. Replacing \texttt{DISKBB} with the relativistic \texttt{KERRBB} model for segment~A yields a formally high value, $a=0.9956^{+0.0003}_{-0.0005}$, but the fit is significantly worse than the phenomenological model for the same number of degrees of freedom ($\chi^{2}/{\rm d.o.f.}=889/860$ against $958/860$), and the spin is strongly degenerate with the mass, distance, inclination and hardening factor, all of which was fixed during the fits.

The spectro-polarimetric fits show that the polarization is carried by the disk. Assigning an independent polarization to the thermal component and to the Comptonized component does not improve the fit significantly ($\Delta$AIC = 0, $\Delta$BIC = +8.8), and in both the \texttt{POLCONST} and \texttt{POLLIN} descriptions the polarization of \texttt{POWERLAW} remains undetermined. Given that this component contributes a negligible fraction of the band flux, such a non-detection is the expected outcome. 

The rise of the PD towards the upper end of the \ixpe band is therefore the only indication of a contribution from returning radiation in the present data, and the fact that it is accompanied by neither a spectral signature nor a measurable rotation of the PA leaves its interpretation open. Establishing the effect of returning radiation and constraining the spin of the black hole will require longer exposures and polarimetric coverage beyond the \ixpe band.

\section{Conclusions}\label{sec:con}

We have presented a coordinated \ixpe, \nustar and \swift campaign on the low-mass X-ray binary 4U~1957+115, carried out in October and November 2025 and complemented by a re-analysis of the May 2023 \ixpe pointing. The 2--8\,keV polarization measured by \ixpe in 2025 is PD $=(2.0\pm0.3)\%$ at PA $=(-42\pm5)^{\circ}$, which agrees within the uncertainties with the values of $(1.9\pm0.6)\%$ and $(-41.8\pm7.9)^{\circ}$ reported for the 2023 observation \citep{Marra2024}. When the 2025 exposure is divided into two segments separated by about one month, segment~B alone reproduces this result, with PD $=(2.0\pm0.3)\%$ and PA $=(-43\pm5)^{\circ}$, whereas the shorter segment~A does not yield a significant detection, its PD lying below MDP$_{99}$. The two segments are therefore consistent with a single, unchanging polarization.

The PD stays close to 2\% between 2 and 6\,keV and rises to $(7.7\pm2.0)\%$ in the 6--8\,keV band, which is the first measurement of the high-energy polarization of 4U~1957+115 above MDP$_{99}$. Detected at the $3.8\sigma$ level, this rise is suggestive rather than conclusive, and it is not accompanied by any measurable rotation of the PA: the only deviation among the energy bins, $(-28\pm8)^{\circ}$ in 4--6\,keV, is significant at just $1.8\sigma$ and is attributed to a statistical fluctuation.
Adopting the energy intervals of \citet{Kushwaha2023}, adjusted slightly so that every bin lies above MDP$_{99}$, we find that the PA remains constant across the band.

The spectral data place these results in context. For segment~A, the broad-band fit is dominated by the accretion disk, which accounts for essentially all of the 2--8\,keV flux, with only a weak Comptonized component and a broad iron line at 6.4\,keV.
Replacing \texttt{DISKBB} with the relativistic \texttt{KERRBB} model returns a formally high spin, but the fit is significantly worse than that of the phenomenological model, and the spin remains strongly degenerate with the other \texttt{KERRBB} parameters; the continuum alone therefore does not allow a reliable estimate of the black-hole spin.
Segment~B, which lacks hard X-ray coverage and from which the polarization is measured, is also described by \texttt{MBPO*TBABS*(DISKBB+POWERLAW+GAUSS)}, where all parameters of the \texttt{POWERLAW} and \texttt{GAUSS} components are frozen at their segment~A values except for their normalizations, and with absorption consistent with the segment~A value with a somewhat higher disk temperature and flux. The source thus remained in the high/soft state throughout the campaign, so that the same continuum provides a reliable baseline for the spectro-polarimetric analysis.

The spectro-polarimetric fits to segment~B recover a constant polarization of the disk, consistent with the model-independent measurement. An energy-dependent description is not required: the improvement it provides is not statistically significant. The polarization is therefore attributed to the accretion disk, which dominates the flux in the band where it is measured.

The constancy of the PD and PA between 2023 and 2025 suggests that the emitting geometry of 4U~1957+115 has remained stable. A constant PA is compatible both with a slowly rotating black hole and with a rapidly rotating one, for which a sufficiently high albedo shifts the rotation of the polarization plane caused by returning radiation below 2\,keV. The two cases differ instead in the energy dependence of the PD. The rise of the PD towards 6--8\,keV is the only indication of returning radiation in the present data, and the absence of either a spectral signature or a measurable PA rotation leaves its interpretation open. Longer exposures and polarimetric coverage beyond the \ixpe band will be required to establish the contribution of returning radiation and to constrain the spin of the black hole.

\section*{Acknowledgements}

This work is supported by National Natural Science Foundation of China (grant No. 12422306), and Natural Science Foundation of Guangxi (grant No. 2025GXNSFDA02850001), and Bagui Scholars Program (XF). 
This work is also supported by the Guangxi Science and Technology Innovation Platform Program (Leitai Action Plan, Grant No. Guike LT2600640026), Guangxi Key R$\&$D Program (Guangxi Funeng Action Plan, Grant No. Guike FN2504240040), and the ``Guangxi Highland of Innovation Talents'' Program.
\section*{Data Availability}
The \ixpe, \nustar and \swift data analyzed in this paper are publicly available from the \texttt{HEASARC} archive at \url{https://heasarc.gsfc.nasa.gov}, and the \swift snapshots data from the UK Swift Science Data Center at \url{https://www.swift.ac.uk}.



\bibliographystyle{mnras}
\bibliography{bibl} 




\appendix


\bsp	
\label{lastpage}
\end{document}